\newcommand{\PaperTitle}{Behind the Façade: Towards Automated Fingerprinting and Identification of TLS Server Libraries}

\documentclass[10pt,sigconf,letterpaper,nonacm]{acmart}

\usepackage{enumitem}
\usepackage{cleveref}
\usepackage{glossaries}
\usepackage{booktabs}
\usepackage{microtype}

\graphicspath{{img}}

\newacronym{OS}{OS}{operating system}
\newacronym{C2}{C2}{command and control}
\newacronym{TLS}{TLS}{Transport Layer Security}
\newacronym{SSL}{SSL}{Secure Sockets Layer}
\newacronym{ALPN}{ALPN}{application layer protocol negotiation}
\newacronym{TPG}{TPG}{TLS Party Generator}
\newacronym{TDL}{TDL}{TLS Docker Library}
\glsdisablehyper

\author{Ben Swierzy}
\email{swierzy@cs.uni-bonn.de}
\orcid{0009-0003-0485-4791}
\affiliation{%
  \institution{Fraunhofer FKIE \& University Bonn}
  \city{Bonn}
  \country{Germany}
}
\author{Timo Pohl}
\email{pohl@cs.uni-bonn.de}
\orcid{0009−0002−3760−7976}
\affiliation{%
  \institution{University Bonn}
  \city{Bonn}
  \country{Germany}
}
\author{Marc Ohm}
\email{ohm@cs.uni-bonn.de}
\orcid{0000-0002-2913-5270}
\affiliation{%
  \institution{University Bonn \& Fraunhofer FKIE}
  \city{Bonn}
  \country{Germany}
}
\author{Michael Meier}
\email{mm@cs.uni-bonn.de}
\orcid{0009-0006-8199-5004}
\affiliation{%
  \institution{University Bonn \& Fraunhofer FKIE}
  \city{Bonn}
  \country{Germany}
}

\begin{document}

\title{\PaperTitle}

\begin{abstract}
\gls{TLS} is the predominant protocol for ensuring the security of Internet communications.
While numerous vulnerabilities are associated with the protocol, the majority of issues is caused by flaws in the implementation of \gls{TLS} libraries.
However, due to the unknown distribution of \gls{TLS} libraries across the Internet, estimating the number of affected servers is challenging.
Existing research in the area of \gls{TLS} fingerprinting is directed towards application fingerprinting which provides little benefit in estimating \gls{TLS} server library popularity.
To improve the situation, we propose TLSident, an active fingerprinting technique aimed at identifying \gls{TLS} libraries powering server applications in an opaque box scenario.
Backed by methods from specification-guided testing, TLSident derives stable fingerprinting features by comparing the behavior of various configurations and versions of \gls{TLS} libraries.
It achieves a precision of up to 88\% on real-world applications.
Furthermore, we roughly estimate the current state of deployed \gls{TLS} server libraries in the real world by using TLSident for scanning web and mail server ports on a large sample of the public IPv4 address space.
This showcases the general utility in for expressive impact assessments when new vulnerabilities in \gls{TLS} server libraries are discovered.
\end{abstract}

\maketitle

\glsresetall

\section{Introduction}

Emerging from the old \gls{SSL} protocol, \gls{TLS} has become the predominant security protocol on the Internet.
It promises confidentiality, integrity and authenticity for network communications which are required throughout most modern connected applications.
\gls{TLS} is specified across dozens of RFCs.
While, at the time of writing, RFC 5246~\cite{Rescorla2008} and RFC 8446~\cite{Rescorla2018} are the most important documents specifying the most frequently used versions TLS 1.2 and TLS 1.3, a plethora of other RFCs extend or deprecate parts of these standards.
Even though complexity was reduced in recent specifications, TLS has been associated with a significant amount of vulnerabilities over the years.
The majority of these were caused by bugs in library implementations, emphasizing the complexity of the protocol and the difficulty of implementing it correctly.
ROBOT is a prime example for such a vulnerability, where Bleichenbacher oracles were found in many TLS implementations due to the complexity of their specified mitigations~\cite{Boeck2018}.

In this paper, we explore the problem of fingerprinting TLS server libraries.
Here, the objective is to identify the library powering an unknown TLS application on a server, which serves two primary purposes.
First, when a novel vulnerability is identified in a TLS library, its impact can be immediately estimated by leveraging knowledge of the popularity of the respective library in production environments.
Second, developers of open source TLS libraries may use such non-invasive telemetry data to showcase their global impact, which is helpful when applying to governmental funding programs, given the unreliability of other common impact metrics~\cite{swierzy2025exploring,Koch2024}.
Prior methods in the context of this problem focus on fingerprinting applications instead of libraries, primarily through cryptographic parameters.
While such fingerprints are capable of identifying specific applications, they are not robust against configuration changes, since libraries must be integrated and configured by the application on top which is highly individual~\cite{Mendez2013}. 
However, there are indicators that interoperability issues~\cite{Maehren2022} and deliberate non-conformance~\cite{s2n2025} offer the potential for distinguishing deployments on a library level.
In this context, we make the following key contributions.
\begin{itemize}
    \item We transfer specification-guided software testing approaches into the realm of active fingerprinting to, in the end, select 77 suitable features in an automated process for our proposed fingerprinting method \emph{TLSident}.
    \item We present the \gls{TPG}, a tool which is able to create a TLS server for a specified library, version and configuration to facilitate scientific analysis of the influence of configurations.
    \item For a selection of well-known ports, we scan a sample of the public IPv4 address space to obtain a first impression on the state of deployed TLS server libraries.
    With a careful result interpretation, we attribute the majority of detections to OpenSSL and reveal that many TLS libraries do not appear to be widely utilized for server functionality on the Internet.
\end{itemize}
All measurements, programs and evaluations are publicly available\footnote{\url{https://drive.google.com/drive/folders/1Er0zPJgn6yVuGLEoU1_L8JHmmRGS76Ft}}.
The remainder of the paper is structured as follows.
In \Cref{sec:background,sec:related-work}, we study background and related work, followed by an introduction of our fingerprinting method in \Cref{sec:methodology}.
An evaluation along with Internet measurements is presented in \Cref{sec:evaluation} and, along with the methodology, discussed in \Cref{sec:discussion}.
We conclude in \Cref{sec:conclusion}.

\section{Background}
\label{sec:background}
 
TLS is designed to provide a layer of confidentiality, authenticity and integrity for network communications.
In this paper, we utilize and discuss many high-level concepts from TLS 1.2 and 1.3 which we briefly introduce in this section.

The central component of TLS is the handshake protocol which results in both parties obtaining cryptographic parameters for the subsequent session.
For this, the client sends a ClientHello message with a list of proposed cipher suites which represent a set of cryptographic algorithms for key exchange, authentication, encryption and integrity.
Other parameters such as supported groups, application layer protocols, and maximum fragment lengths are negotiated through extensions.
According to its priority configuration, the server selects algorithms supported by both parties and returns them in a ClientHello.
Additionally, it sends its certificate for authentication.
Optionally, it may also request a certificate for client authentication, although this functionality is often unused.
All handshake and application data messages are wrapped into so-called records which represent the logical unit of encryption and integrity protection.
In case an issue occurs, the alert protocol is utilized.
An alert comprises a level of either warning or fatal and an associated description.
Warning alerts are typically sent with description CloseNotify, signaling the end of communication from a party.
If a fatal error is sent, both peers must terminate the session.
In case another connection is established, the parties may use optional session resumption features to increase the efficiency of the new handshake.

\section{Related Work}
\label{sec:related-work}

This research is an advancement in a long history of work in the field of network fingerprinting.
With respect to TLS, most authors focus on application fingerprinting.
JA4S~\cite{Althouse2023} and JARM~\cite{Althouse2020} are widely recognized non-academic techniques for fingerprinting TLS servers.
While JA4S is a passive fingerprint, JARM actively sends 10 specially constructed ClientHellos to the server.
Both have in common that the resulting fingerprint is based on the selected cipher suites and extensions.
\citeauthor{Sosnowski2023}~\cite{Sosnowski2023} improve upon JARM's performance in identifying \gls{C2} servers but requiring twice as many requests.
In their follow-up work~\cite{Sosnowski2024} they systematically construct their ClientHello probes to reduce the amount of requests at the cost of detection performance.
In contrast, \citeauthor{Theofanous2024}~\cite{Theofanous2024} analyze the cipher suite selection logic of TLS servers to build a large dataset.
Training a classification model, they are able to classify maliciousness of \gls{C2} servers and attributing them to malware families.
\citeauthor{Kotzias2018}~\cite{Kotzias2018} examine the other communication end and create a large database of TLS client fingerprints combining passive methods on a historic dataset and active methods through an Internet scan.
Their analysis focuses on the temporal development of observable protocol features.
These fingerprinting approaches derive most features from configurable values and restrict themselves to the first round trip of messages.
Therefore, they are subject to the same limitations as application fingerprints.

Only few works focus on the identification of libraries in use.
\citeauthor{Nemec2017}~\cite{Nemec2017} observe intricate differences in RSA prime generation in cryptographic libraries.
This facilitates an estimation of the library usage by evaluating the RSA key moduli from certificates found in web datasets.
While many TLS libraries are backed by their own cryptographic libraries, their popularity in RSA key pair generation has no clear connection to their deployment as TLS servers on the web, which is the focus of this paper.
Furthermore, due to the probabilistic nature of key generation there is uncertainty in the attribution of a single public key.
In contrast, the method presented in this paper is deterministic.
\citeauthor{Zirngibl2024}~\cite{Zirngibl2024} consider active server fingerprinting for the QUIC protocol.
They handcraft feature probes for error messages, transport parameters and their order.
Similar to us, they acknowledge the influence of library configurations and cope with this by discarding all parameter values.
Unfortunately, while TLS and QUIC are related on a technical level, the protocol differences do not allow their results to be transferred to TLS.
Furthermore, their selected features are chosen based on expert knowledge which increases the difficulty to reason for an adequate choice.

\begin{figure*}
    \centering
    \includegraphics[width=\textwidth]{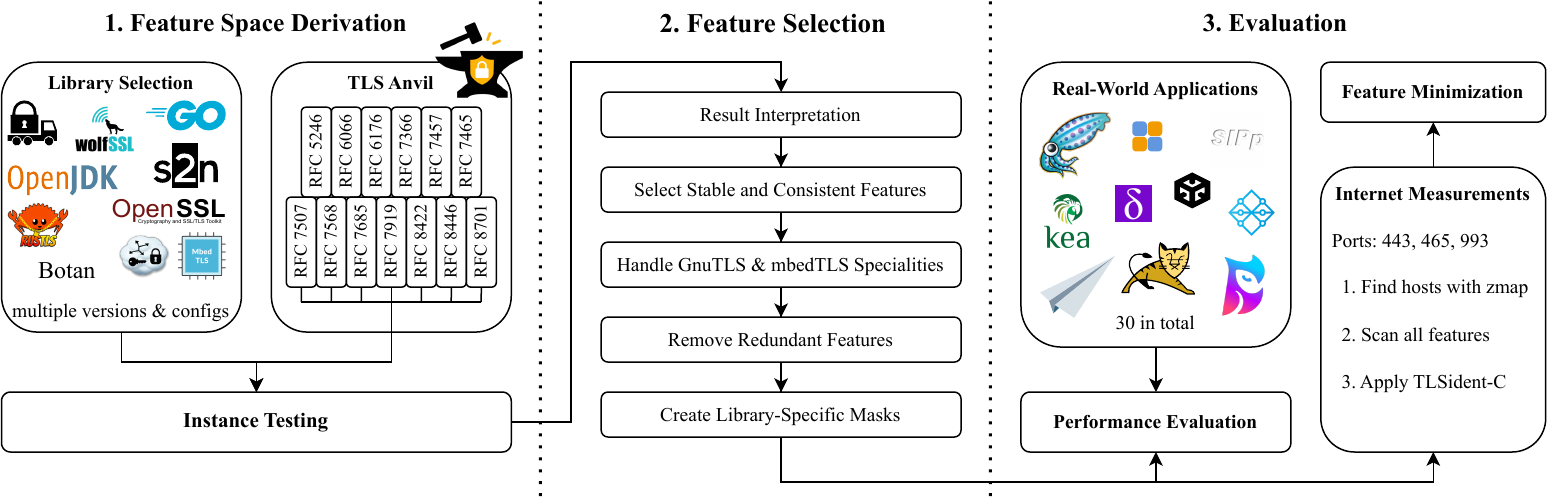}
    \caption{Overview of our methodology for deriving an initial feature space, selecting stable features for TLSident and evaluating the algorithm on real-world applications and Internet measurements.}
    \label{fig:method}
\end{figure*}

More generally, in 2011 \citeauthor{Shu2011}~\cite{Shu2011} presented a formal methodology how to solve network protocol fingerprinting using parameterized extended finite state machines.
Their approach is motivated by the observation that protocol specifications were becoming too complex for efficient manual analysis which certainly proved to be true.
Despite their sound concept, they require a complete state machine representation of the protocol including all parameters, which can be provided manually or is automatically learned.
For the complexity of TLS, both is infeasible.
The first requires huge manual effort while model learning could only be performed with practical restrictions in the underlying alphabet~\cite{DeRuiter2015}.
Still, \citeauthor{Rasoamanana2022}~\cite{Rasoamanana2022} pursued this approach and contributed an active TLS library fingerprinting method called \emph{pylstar-tls}.
We utilize this algorithm as a baseline in our performance evaluation.

In case software outputs a banner with its version, fingerprinting has a trivial solution --- even in the network scenario.
Nonetheless, this technique can lead to scientifically relevant results which are difficult to obtain otherwise.
Exemplary, \citeauthor{West2022}~\cite{West2022} analyze the update patterns of OpenSSH servers on the Internet.
They reveal that upstream vulnerability patches do not lead to updated instances but backports by the distributors do.
However, this result will likely vary for TLS libraries as OpenSSH is usually deployed on the host system, while TLS server can also reside in containerized environments with distinct update and installation procedures.


\section{Methodology}
\label{sec:methodology}

%
%

In comparable scenarios, previous work has examined state machines~\cite{Rasoamanana2022} and expert-selected properties~\cite{Zirngibl2024} as feature spaces.
However, specifically for robust TLS library fingerprinting, these show scalability issues in efficiently covering all facets of the specification.
Therefore, we propose to adopt methods from specification-guided testing for TLS.
Their inherently reduced coupling of the formulated requirements to the implementation's configuration, extensive protocol coverage and high level of semantic information~\cite{Swierzy2024} render them highly suitable.

Recently, TLS Anvil~\cite{Maehren2022} has been presented as a publicly available approach combining specification-guided testing with methods from combinatorial $t$-way testing.
It works in an opaque box scenario over the network and is divided into two different stages.
In the first stage, TLS Anvil detects the configured capabilities of the server.
This includes enabled protocol versions, cipher suites and supported extensions.
Based on the measured capabilities, the set of applicable requirements from RFCs is selected.
Then, the second stage is executed, which performs $t$-way testing on variables such as cryptographic parameters, extensions and fragmentation settings.
The overall test case result is either strictly succeeded, conceptually succeeded (e.g., closing the connection without an alert), partially failed or fully failed.

Conceptually, this specification-guided approach is transferred to fingerprint generation by running both stages on a set of selected TLS server instances.
Every test case resembles a potential feature.
If test cases do not strictly succeed, their failure reasons are encoded into a subset of 24 values derived from all possible observed output messages of TLS Anvil.
In conclusion, our fingerprinting method TLSident builds upon the extracted specification requirements of TLS Anvil to devise a novel algorithm for feature selection and fingerprinting (cf. \Cref{fig:method}).

\subsection{Library Selection}

Active fingerprinting requires the generation of a fingerprint database to detect implementations afterwards.
For this, it is necessary to select relevant libraries.
It is impractical to consider all available TLS implementations, as there exist many outdated, unmaintained and niche libraries which are unlikely to be deployed in practice.
Therefore, we aim to consider the most relevant TLS libraries.
According to w3techs statistics~\cite{W3Techs2025}, Debian and Ubuntu are the most popular known server operating systems.
Previous results have indicated that software on Linux servers primarily stems from the distribution repositories~\cite{West2022}.
Therefore, our selection comprises of all TLS libraries available in these repositories: Botan, GnuTLS, Go's standard library, mbedTLS, NSS, OpenSSL, OpenJDK's security provider, rustls, and wolfSSL.
Additionally, we consider s2n, a TLS implementation developed by Amazon, as a comparable analysis for QUIC found significant usage in the AWS address ranges~\cite{Zirngibl2024}.
While there exist further well-known open-source TLS libraries such as BoringSSL, we could not find any indicators for widespread server-side use.

It should be noted that an increasing adoption of containers promotes different software distribution channels.
Therefore, we design our methodology to take the presence of unknown TLS libraries into account.
Furthermore, the automated methodological steps presented in this section are independent of the concrete library selection.
Thus, the fingerprinting scheme behind TLSident remains relevant even there is a shift in library popularity in the future.

\subsection{Configurations \& Versions}
\label{sec:configurations-versions}

Most TLS libraries do not support out-of-the-box usage.
Application developers are required to configure the library and to appropriately integrate the API into their software.
Furthermore, they implicitly decide on the library's version.
It is essential to account for this observation during fingerprint generation to prevent overfitting.

Combinatorial explosion prevents an exhaustive analysis of all possible configurations.
To maximize the significance of the chosen configurations, we analyze common TLS configurations in the wild.
For this, we first enumerate relevant IPv4 hosts with TCP SYN scans using zmap~\cite{Durumeric2013}.
In alignment with the focus of the evaluation, we probe ports 443 (HTTPS), 465 (SMTPS) and 993 (IMAPS).
For this preliminary analysis, a uniform random sample of 5000 hosts is selected per port and further analyzed with help of the testssl.sh~\cite{testssl} tool.

The results exhibit clear configuration trends.
First, a standard set of capabilities such as TLS 1.2, AES ciphers and elliptic curves is supported by the majority of servers.
Second, there is a partitioning of servers into modern configurations with support for TLS 1.3 and into compatibility-focused configurations which support TLS 1.0, TLS 1.1 along with traditional cipher suites and extensions.
There are no notable configuration differences observed between the selected ports.
With this result, we decide to derive a TLS library configuration from each cluster for the fingerprint generation.
Besides, we choose multiple versions for each library.
Since most libraries under consideration offer functionalities without relevance to our scenario, e.g., X.509 certificate handling, we refrain from using every release.
Instead, we sample all libraries in approximately two-year intervals since 2018, marking the release year of TLS 1.3.
This way, the analysis is limited to a reasonable size and skips, for example, hundreds of OpenJDK releases that do not affect the respective TLS implementation.

\glsreset{TPG}
\glsreset{TDL}
Along with this work we release the \gls{TPG}, a tool which is able to generate a TLS server for a given library, version and configuration.
Its input follows a unified configuration format, which is used to configure the specified library and version to the extent allowed by its API.
Therefore, the \gls{TPG} facilitates effective dynamic analysis across configurations improving upon existing projects like the \gls{TDL}~\cite{Maehren2022} that only offer a single static configuration.
To prove this effectiveness with respect to TLS library fingerprinting, we include builds from the \gls{TDL} in our evaluation in \Cref{sec:importance-of-configurations}.

\subsection{Feature Space}
\label{sec:feature-space}

In total, TLS Anvil offers 271 test cases applicable to servers of which 248 are applicable to our instances.
The remainder requires additional features like client authentication, which are not enabled.
Each of these tests corresponds to a potential feature $f$ which form our potential feature space $\mathcal F'$.
In our scenario, we treat the features as functions mapping an unknown server instance $\mathcal I$ to a discrete feature value from a set $\mathcal V$.
During exploration of test case failure reasons, we observed a large variety of failure messages across versions, configurations, implementations and selected TLS parameters.
To reduce overfitting, we decide on three coarse feature values comprising $\mathcal V$: \emph{successful}, \emph{failed} and \emph{not executed}, where \emph{not executed} covers the case in which the server does not support the corresponding TLS feature.

Nonetheless, we need to precisely define which implementation behavior corresponds to each value.
While the general test case design primarily focuses on specification conformance, we found several of the analyzed traits to be in the scope of the application's usage of a library instead of the library itself.
Mainly, we observed the following three cases:
\begin{enumerate}
    \item Managing the TCP socket for communication is responsibility of the application, either directly or indirectly through library-specific wrappers around the typical system calls.
          The TLS specification mandates sockets to be closed after a fatal alert has been send~\cite{Rescorla2008}. 
          Thus, observing non-conformance to this requirement reveals nothing about the underlying library.
    \item Sending a warning alert with description CloseNotify is optional for all libraries.
          In consequence, such behavior must never be treated as \emph{failed} for any feature.
    \item With mbedTLS and GnuTLS, our library selection contains two libraries which entrust application developers with alert management.
          Therefore, unexpected behavior such as missing alerts, multiple alerts or incorrect alerts may be observed.
          As such behavior is an essential aspect of distinction, we introduce a fourth, virtual feature value: \emph{failed by alert}.
          Features obtain this value if the alert behavior is the sole reason a feature would take a value of \emph{failed}.
          When comparing it to the reference fingerprints of mbedTLS and GnuTLS, these features are mapped to \emph{successful}.
          For all other candidate libraries, they are considered equivalent to \emph{failed}.
\end{enumerate}

\subsection{Feature Selection}
\label{sec:feature-selection}

\begin{figure}
    \centering
    \includegraphics[width=\columnwidth]{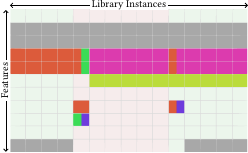}
    \caption{%
        Impression of typical result patterns during the feature selection process.
        Columns represent library instances $\mathcal I$ and rows the potential features $f$.
        Distinct bright colors denote distinct TLS Anvil test case failure reasons $f(\mathcal I)$ with gray referring to \emph{not executed}.%
    }
    \label{fig:dense-table}
\end{figure}

For manual exploration, the feature space can be visualized as a grid containing the values of $f(\mathcal I)$ for all potential features $f\in\mathcal F'$ and reference instances $\mathcal I$.
\Cref{fig:dense-table} shows common patterns found in the grid.
For most libraries we observe a significant amount of failing tests albeit not in a fully consistent manner.

To select suitable features for fingerprinting, we define two abstract notions of stability for a feature $f$ in conjunction with a library $l$.
\textbf{Version stability} $v(l,f)$ denotes whether a feature exhibits the same value throughout different versions of a library.
For example, if a bug is only present in a single version, the version stability of a corresponding feature would be low.
\textbf{Configuration stability} $c(l,f)$, on the other hand, focuses on the behavior across configurations.
Maximum configuration stability is given if $f$ is observable in both configurations of library $l$ if applicable.
Both metrics are measured as the fraction of stable instance pairs compared to all analyzed instance pairs.
For example, given 4 library versions in 2 configurations we would obtain 4 instance pairs.
If for all but the last instance pair both configurations behave the same, then the resulting configuration stability would amount to 0.75.
To obtain suitable fingerprinting features, we combine both variants into a single stability metric $\mathbf s(l,f)$ with values ranging from 0 (not stable) to 1 (fully stable).
\[ \mathbf{s} = \frac{\max\left(v, c\right) + v \cdot c \cdot a}{2} \]
In this formula, $a(l,f)$ denotes the applicability of feature $f$ to library $l$ under consideration, i.e., the fraction of instances which fulfill all prerequisites for a test.
We use this stability metric to adequately formalize an intuitive manual rating process.
Features should be measurable, at least version stable or configuration stable, and the other stability metric should demonstrate at least half fulfillment.
Accordingly, we set a default threshold stability of 0.75 for a potential feature to qualify for the fingerprinting scheme.
Furthermore, our large feature space allows to discard all features where any instance of the library under consideration achieves a value of \emph{successful}.
In general, this last selection step is not necessary but allows us to minimize the amount of considered reference fingerprints and to reduce the complexity of the fingerprinting scheme proposed in \Cref{sec:tlsident}.

This methodology results in the selection of an average of 15.7 features per library.
Accounting for shared features, we obtain a total fingerprint feature set size of 96.
In this set, we find 19 redundant features, i.e., features which exhibit the same results across all tested instances.
We discard these redundancies for efficiency reasons and obtain our set of 77 fingerprinting features $\mathcal F$.
The selected features for each library are compiled in \Cref{sec:all-features}.
While the methodology works well for the majority of libraries, Botan is an exception since no features for Botan surpassed our stability threshold.
This is caused by the significant rework between Botan 2 and Botan 3 which added TLS 1.3 support, removed deprecated features and significantly changed the API.
Consequently, we create separate fingerprints for those, i.e., the stability threshold is not modified but Botan 2 and 3 are treated as independent libraries.
Overall, this results in the following mask sizes for each library: Botan 2 (4), Botan 3 (6), GnuTLS (1), Go (12), mbedTLS (2), NSS (3), OpenJDK (18), OpenSSL (6), rustls (23), s2n (38), wolfSSL (19).
The included features are highly diverse, ranging from unexpected alert codes over protocol continuation after specific violations to rejecting client hellos with large amounts of cipher suites.

\subsection{TLSident}
\label{sec:tlsident}

Based on the set of selected features, we derive the methodology for TLSident.
Before, we measure all features in $\mathcal F$ on all selected library versions through the \gls{TDL} instead of the \gls{TPG}.
Generally, we observe the failing test cases to be a superset of those found priorly.  
This implies that different usage and configuration patterns may cause additional tests to fail which is an issue for deriving robust fingerprints.
This phenomenon is also visible in \Cref{fig:dense-table} where some features are only exhibited in a single combination of feature value and library instance. 
Consequently, we concentrate TLSident onto features which \emph{failed} and disregard \emph{successful} features to handle this observation.
To implement this in an algorithm, we associate each library $l$ with its set of stable features represented by mask $m_l$.
More specifically, a mask is a vector with a binary value for each feature: $m_l\in\{0,1\}^\mathcal F$.
When applied to a measurement, it discards all features $f$ for which the entries are not set, i.e., $m_{l,f}=0$.
If the remaining features all evaluate to \emph{failed} or \emph{not executed}, the mask successfully matches.
All masks are applied in descending order by the amount of encoded features with the first match being returned as detection.
With a different order, it would be possible for a small mask to completely shadow a larger one if the encoded features of the first are a subset of the second.
In case no mask matches, we return \emph{unknown library}.

While TLS Anvil allows to explore a large space of potential fingerprinting features, its reference implementation is not suitable to be integrated into TLSident for large-scale scans.
Therefore, we develop a more lightweight design specifically tailored towards TLSident's selected features.
We condense the feature detection phase to require only around 22 instead of 100 ClientHellos.
Combinatorial testing is costly with few benefits for measuring our features and, therefore, disabled.
Instead, we re-implement the corresponding tests in a more generic fashion and honor the observations from \Cref{sec:feature-space}.
We successfully validate the correctness of the implementation against the output of TLS Anvil.

\section{Evaluation}
\label{sec:evaluation}

With the help of TLSident, we aim to answer four central research questions.
\begin{enumerate}[label=\bfseries RQ\arabic*\normalfont]
    \item How influential are server configurations for library fingerprinting?
    \item How effective is TLSident in detecting the TLS library of server software?
    \item What libraries power TLS servers on the Internet?
    \item Is it feasible to increase the efficiency of TLSident without losses in detection performance?
\end{enumerate}
Accordingly, we first analyze TLSident in a controlled environment to estimate its performance.
Second, we scan a sample of IPv4 servers on selected ports to capture the state of publicly reachable TLS server libraries.
Finally, we examine strategies to minimize the amount of measurements for TLSident's detection.

\subsection{The Importance of Configurations}
\label{sec:importance-of-configurations}

The \gls{TPG} offers a unique approach in analyzing TLS library configurations.
To answer \textbf{RQ1}, we compare it to the scenario where feature selection is based on the \gls{TDL} which runs the default demo programs shipped with each library.
This baseline is representative as the majority of research in the area of TLS implementations neglects configurations and relies on the default programs~\cite{Swierzy2024}.
In detail, we select fingerprints by re-applying our methodology from \Cref{sec:feature-selection}.
Botan, Go, OpenJDK, rustls, and wolfSSL are excluded due to their lack of support for at least two versions in the \gls{TDL} or exits on startup.

We evaluate the benefit of configuration consideration through the metric of cross-stability.
This entails the calculation of stability metrics for all stable feature-library combinations of the opposing approach.
As configuration stability is not applicable to the \gls{TDL} due to the fixed configuration, we utilize a simplified stability metric $\mathbf{s}'$ in this case.
\[ \mathbf{s}' = \frac{v + v \cdot a}{2} \]

\begin{figure}
    \centering
    \includegraphics[width=\columnwidth]{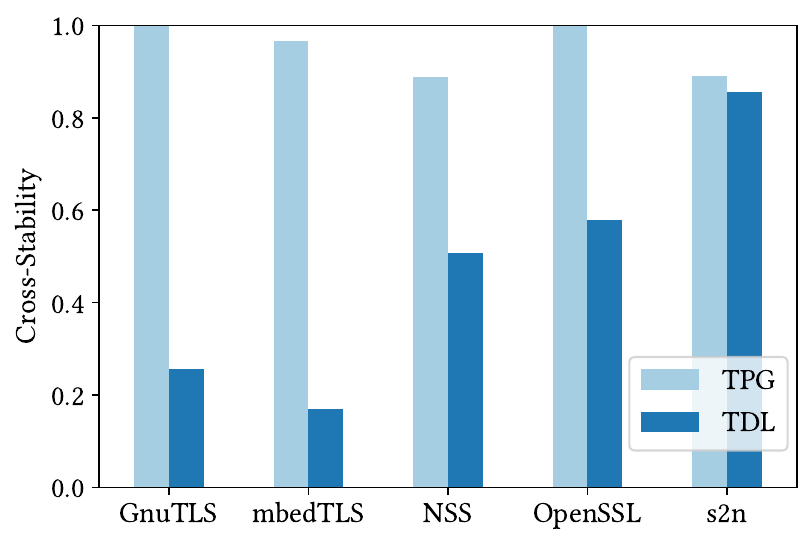}
    \caption{Cross-stability when deriving features from the mentioned instance generation method and applying it to the opposite.}
    \label{fig:cross-stability}
\end{figure}

The results reveal a significant gap.
Averaged over all libraries, the feature selection based on TPG has a stability of 0.95 on the \gls{TDL} but only 0.48 in the opposite direction.
While the cross-stability with features from TPG instances is consistently better, a more detailed look reveals a discrepancy between the libraries (see \Cref{fig:cross-stability}).
For instance, we observe only a small advantage for s2n, while the gaps for GnuTLS and mbedTLS are clearly more significant.
This variety is explained by the configuration surface of the respective libraries.
Both, GnuTLS and mbedTLS, mandate much more configuration and decisions by the application developer.
Conversely, s2n is designed to require only minimal configuration by selecting one of multiple pre-defined policies.
Therefore, we conclude that it is essential for a reduction of overfitting to cover various library usages if the library permits.

Additionally, we analyze the potential of classical ServerHello fingerprints for library identification on the example of JARM~\cite{Althouse2020}.
When running JARM on all \gls{TPG} instances generated in \Cref{sec:configurations-versions}, we obtain a set of 43 distinct fingerprints.
While on average each fingerprint corresponds to 2.4 instances and distinct libraries can be reliably distinguished, the central limitation of this approach is seen in the configuration stability which amounts to zero.
Thus, JARM fingerprints do not generalize to library fingerprinting.
Overall, we conclude that configurations are essential for robust TLS server library fingerprints (\textbf{RQ1}).

\subsection{Controlled Environment}

Assessing the performance of TLS library fingerprinting requires a set of annotated yet diverse deployments.
While arbitrary servers on the Internet offer a high diversity, we do not know of any reliable method to manually determine annotations with the TLS library in use.
The collection of application banners such as the HTTP \texttt{Server} header is not reliable as the corresponding application might be run behind a reverse proxy managing TLS connections for them.
Thus, we utilize a more controlled setup by selecting three applications for each considered library and running them locally.
We employ the following methodology to obtain our application selection.
First, we query all Debian packages that depend on the library under consideration.
Furthermore, we require the package description to indicate some kind of server functionality.
From this list, we randomly sample entries and manually confirm that, indeed, the applications provide TLS functionality based on the considered library.
This methodology works well but does not provide sufficiently many packages for some server libraries in our selection.
In this case, we fall back on GitHub code search to find additional packages.
There, we build the search string from a characteristic server function of the library, the project's programming language and the assertion that it is not tagged as fork.
For example, the search query corresponding to Botan is \texttt{Botan::TLS::Server AND (lang:C OR lang:C++) AND NOT is:fork}.
As GitHub only outputs the first 100 results, we select the 3 projects with most stars after validating that they are not a copy of the library's sample binary and they fulfill our requirements.
mbedtls and wolfSSL required additional search predicates such as \texttt{NOT path:**/ssl.h} to obtain results beyond untagged forks and reused code.
Afterwards, we create Dockerfiles which install the application package from the Debian registry or build the corresponding source distributions and configure them appropriately.
It should be noted that some of the selected projects are niche hobby projects which have been unmaintained for up to 12 years, especially for NSS, s2n, and Botan.
Albeit conceptually suitable, we had to rule out some of these applications for various reasons, e.g., build errors, segmentation faults during handshake attempts or lack of documentation.
In consequence, we ascertain three applications per library to be the upper bound of which is consistently obtainable through this methodology.
We eliminate potential configuration errors, e.g., for applications supporting multiple TLS libraries, by analyzing the virtual memory map of the process and ensuring that only the desired TLS library is loaded.
All versions and revisions in the Dockerfiles are pinned wherever possible to facilitate reproducibility.
The complete selection is shown in \Cref{tab:apps}.

\begin{table}
    \centering
    \caption{List of selected applications for each library including their distribution channel and revision time as context. For GitHub, brackets include the amount of stars.}
    \begin{tabular}{llcc}
        \toprule
        \textbf{Library} & \textbf{Application} & \textbf{Distribution} & \textbf{Rev Time} \\
        \midrule
        Botan & Botanio   & GitHub (0) & 2016 \\
              & Kea       & Debian & 2025 \\
              & Proxtopus & GitHub (1) & 2025 \\
        \midrule
        GnuTLS & inspIRCd & Debian & 2025 \\
               & knot     & Debian & 2025 \\
               & squid    & Debian & 2025 \\
        \midrule
        Go & CNS     & GitHub (340) & 2022 \\
           & LedisDB & GitHub (4.1k) & 2020 \\
           & nsq     & GitHub (25.8k) & 2025 \\
        \midrule
        mbedTLS & cuberite   & GitHub (5.3k) & 2025 \\
                & lighttpd   & Debian & 2025 \\
                & mistserver & GitHub (459) & 2025 \\
        \midrule
        NSS & lighttpd   & Debian & 2025 \\
            & Qpid C++   & GitHub (0) & 2016 \\
            & ReOpenLDAP & GitHub (256) & 2025 \\
        \midrule
        OpenJDK & ApacheDS & Debian & 2023 \\
                & Jetty    & Debian & 2025 \\
                & Tomcat   & Debian & 2025 \\
        \midrule
        OpenSSL & pen     & Debian & 2017 \\
                & prosody & Debian & 2025 \\
                & stunnel & Debian & 2024 \\
        \midrule
        rustls & dufs          & GitHub (9k) & 2025 \\
               & pgcat         & GitHub (3.7k) & 2025 \\
               & piping-server & GitHub (304) & 2025 \\
        \midrule
        s2n & dawnhttpd  & GitHub (1) & 2020 \\
            & hh         & GitHub (27) & 2018 \\
            & protosuite & GitHub (0) & 2019 \\
        \midrule
        wolfSSL & lighttpd & Debian & 2025 \\
                & SIPp     & Debian & 2025 \\
                & WSServer & GitHub (206) & 2020 \\
        \bottomrule
    \end{tabular}
    \label{tab:apps}
\end{table}

For the evaluation, we instantiate every application, measure it using TLSident and compare the detection to the ground truth.
The performance of TLSident is compared to the baseline algorithm \emph{pylstar-tls}~\cite{Rasoamanana2022}, a state machine fingerprinting approach and the sole established algorithm we could find, that matches our problem statement.
Since \emph{pylstar-tls} lacks detailed descriptions how it shall be applied to library fingerprinting, we decided to apply the algorithm as follows.
For each \gls{TPG} library instance, we extract a state machine for a TLS 1.2 and TLS 1.3 handshake.
During detection, we attempt to extract both state machines and match it to the observed state machines using a structural graph isomorphism disregarding edge labels.
It should be noted that the consideration of edge labels is only able to increase the precision by resolving ambiguities while having a negative effect on the recall.
The learning algorithm is run for at most 24 hours per library and automata with less than three states are discarded as they are likely erroneous.
Detections are classified as \emph{hit} if successful, as \emph{miss} if no library could be matched, or as \emph{fault} if a wrong library is detected.
\emph{pylstar-tls} achieves 1 true hit, 6 ambiguous hits, i.e., two or more libraries matched the state machines, 1 fault and 12 misses.
For the remaining 10 applications, \emph{pylstar-tls} failed to return a meaningful result, either caused by timeouts, non-determinism issues or degenerated state machines.
With benevolent interpretation, this corresponds to a precision of 87.5\% with a recall of 24\%, while a pessimistic estimation would result in 50\% precision and 4\% recall.
It should be noted that the approach requires 84,236 connections on average to return a non-erroneous state machine.
On the other hand, TLSident achieves 16 hits, 4 misses and 10 faults.
This corresponds to a precision of 62\% and a recall of 80\% (\textbf{RQ2}), clearly surpassing the accuracy of the baseline while requiring only 100 connections.
With a more detailed look, we can attribute the majority of misses and faults to two classes.

First, no OpenJDK application has been correctly detected (2 misses, 1 fault).
Each time, a single feature contained in the mask is measured \emph{successful} which indicates slight overfitting.
This is well explainable as the TLS configuration interface of a Java security provider is scattered around method calls on \texttt{SSLParameters} and \texttt{SSLContext} objects as well as key-value-based system properties with complex documentation and frequent changes between versions.
Therefore, it is likely that the configuration coverage in our testing instances is not as extensive as for the other libraries.
If we slightly adjust the detection approach that a single feature of the 18 features contained in the OpenJDK mask may be \emph{successful}, all OpenJDK applications are correctly classified without a negative impact on the other results.

Second, we observe the mask of the correct library to be shadowed by a larger mask which matches as well.
This is the reason for all remaining faults.
Most notably, the manual alert handling in GnuTLS and mbedTLS appears to be problematic with mistserver being the only hit for both libraries.
A detailed look at the measured features shows that up to 90\% have a value of \emph{failed by alert}.
Knot is the most extreme example with only a single \emph{successful} feature.
Consequently, all masks match and TLSident returns s2n as it has the largest mask.
Additionally, we note that shadowing is favored if only few features are measureable and the majority obtains values of \emph{not executed} due to the application's configuration.
To exploit this observation, we introduce a variant, TLSident-C, which follows a conservative approach that returns \emph{unknown} if more than 30 features could not be measured and 3 or more masks match.
This variant is able to increase the precision to 88\% at the cost of a decreased recall of 54\% (\textbf{RQ2}).

To obtain a general impression of the performance on unknown libraries, we complement these results by running TLSident on \gls{TPG}-generated binaries for BouncyCastle and BoringSSL as well as the sample server of LibreSSL.
The results show that no mask matches for the features exhibited by BouncyCastle and LibreSSL, which is correctly interpreted as \emph{unknown}.
For BoringSSL, we observe a match for the mask of NSS which comprises only 3 features.
More severely, all of these features have a value of \emph{not executed} since the analyzed instance lacks support for TLS 1.3.
This highlights another challenge of the masking approach: a mask matching on unmeasurable features provides minimal insights, but simply discarding the candidate promotes erroneous detections.

\subsection{TLS Libraries on the Internet}
\label{sec:internet-measurements}

To answer \textbf{RQ3}, we scan TLS servers on the public-facing Internet.
Since our implementation originates from TLS Anvil, which is backed by the TLS Attacker library~\cite{Somorovsky2016}, it is not very efficient.
Depending on the feature set of a scanned server, fingerprint creation takes between 5 and 10 minutes.
Profiling reveals the majority of runtime to be spent by waiting for server responses caused by the architecture of TLS Attacker.
To the best of knowledge, there exists no framework with the same feature set as TLS Attacker which could facilitate efficiency gains without loss of functionality.
Therefore, the largest efficiency gain we can provoke is limiting the timeouts to 2000 ms for connection establishment and to 500 ms for TLS records.
This reduces the average scan times to 60 seconds in a lab setting.
Still, the memory requirements of a single thread in Java present a bottle neck to scale horizontally.
Therefore, we deploy the following scanning approach.
For the list of reachable IPs from \Cref{sec:configurations-versions}, we use reverse DNS resolution (rDNS) through massdns~\cite{Blechschmidt2025} to obtain a possible domain name.
While rDNS can only be regarded as coarse approximation for domain names configured on the server, it suffices to enable scanning of server name indication (SNI) extension related features.
Then, we select at least one million scan targets uniformly at random and run the scans for 3 days with 2\,s timeout for connection establishment and 0.5\,s for each record.
As scan targets, three well-known ports on which protocols are wrapped by TLS are chosen: 443 (HTTPS), 465 (SMTPS), and 993 (IMAPS).
We scale horizontally as wide as possible without eliciting instabilities.
For the measurements, a server with an Intel Xeon E5-4640 v4 (96 logical cores) and 512 GB of RAM was employed which allowed us to run up to 240,000 scanning processes concurrently on 6 consecutive IP addresses.

The resulting dataset comprises a high rate of unsuccessful scans.
We find two issues to be responsible for this.
First, some scans terminated because no TLS parameters could be found which successfully complete a handshake with the server.
Second, we stumbled upon an issue in TLS Attacker, where it tries to parse the incoming packet as datagram TLS (DTLS).
Unfortunately, we could not determine the root cause of this and suspect either servers sending invalid TLS messages or a bug in the framework.
Due to the high frequency of the error, the latter seems more likely but protocol variants like STARTTLS~\cite{Hoffman2002} are also plausible explanations, since we observe significantly higher error rates for the mail protocols.
Besides, successful scans exhibit a significantly longer runtime compared to the local environment and take on average close to 20 minutes per host.
This is likely caused by a mixture of slow server responses and overhead caused by scheduling of hundreds of thousands of I/O bound concurrent processes.

\begin{figure}
    \centering
    \includegraphics[width=\columnwidth]{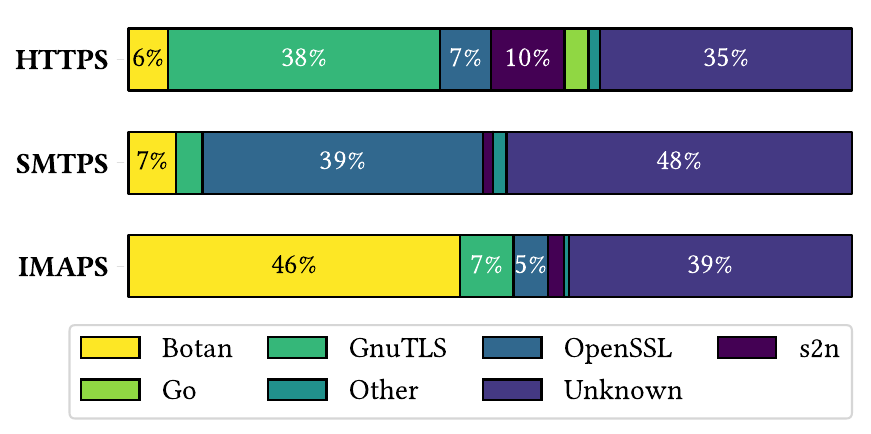}
    \caption{Distribution of TLS libraries observed during the Internet scans with TLSident-C. Libraries with less than 1\% of detections for a given port are grouped as \emph{Other}.}
    \label{fig:library-distribution}
\end{figure}

\Cref{fig:library-distribution} visualizes the results per port for TLSident-C and shows that few libraries dominate the distributions.
There are significant differences for the analyzed protocols.
SMTPS has the least diversity with OpenSSL dominating the other libraries.
It is closely followed by IMAPS where an even larger share is attributed to Botan.
For HTTPS, the largest share is attributed to GnuTLS, but noticeable shares of s2n and Go lead to a larger diversity compared to the other ports.
As expected for TLSident-C, a large share of servers is classified as \emph{unknown}.

Since the performance evaluation revealed an imperfect precision, we manually analyze a sample of 100 results for the largest partition of each port for plausibility.
In IMAPS and SMTPS, we evaluate the application banners returned actively by the server on connection establishment.
For HTTPS, we send a simple GET request instead and evaluate the returned HTTP \texttt{Server} header.
Out of all IMAPS samples sending a banner, 94\% announced themselves as Dovecot with the remainder sending generic anonymous banners.
Dovecot only supports OpenSSL as TLS backend which is an indicator that its detections might be erroneous and should potentially be attributed to OpenSSL.
For SMTPS, surprisingly only 10 servers actively send banners on the TLS connection with 8 identifying themselves as Postfix.
Postfix indeed uses the detected OpenSSL for TLS connections.
The responses for HTTPS are significantly more diverse.
The most frequent occurrences are nginx (29), Akamai Ghost (23) and Apache httpd (8) with 18 servers refusing to send the header.
While nginx only works with OpenSSL, the TLS backend of Akamai Ghost is undocumented.
Apache httpd supports GnuTLS through \verb|mod_gnutls| albeit two orders of magnitude fewer Google results imply it is less popular than the OpenSSL-based \verb|mod_ssl|, which 3 servers actively included in the header value.

It must be noted that banners are not reliable as they are trivial to spoof and the TLS connection may be managed by a reverse proxy/application gateway and not by the application itself.
Nonetheless, we could neither find any IMAPS servers based on Botan nor deem it likely that such a large share of servers use a TCP reverse proxy based on Botan.
Consequently, there is a high chance of a classification error.
Similarly, for HTTPS we expect a significant share of GnuTLS detections to be misclassifications.
For example, there are indicators that Akamai Ghost uses a custom TLS implementation~\cite{Onarlioglu2018}, implying GnuTLS is the most likely classification besides \emph{unknown} since it has the smallest mask.
The results for SMTPS seem plausible.
Overall, we propose the following careful answer to \textbf{RQ3}.
While we find clear differences between ports, few libraries dominate each of them.
Many of the considered libraries seem to have negligible relevance for TLS servers.
OpenSSL appears to be the most popular TLS server library as suggested by the measurements in accordance with the manual analysis.
The prevalence of Botan does not seem plausible while a large share of GnuTLS classifications may be a result of its small mask.
For HTTPS, we observe notable shares of s2n and Go, leading to a larger diversity of libraries compared to both mail ports.
It should be noted that inferential statistics is able to assert high significance for all stated results, but this is not meaningful since any effect can be measured with statistical significance as long as the sample is large enough~\cite{Cohen1994}.

\begin{figure*}
    \centering
    \includegraphics[width=\textwidth]{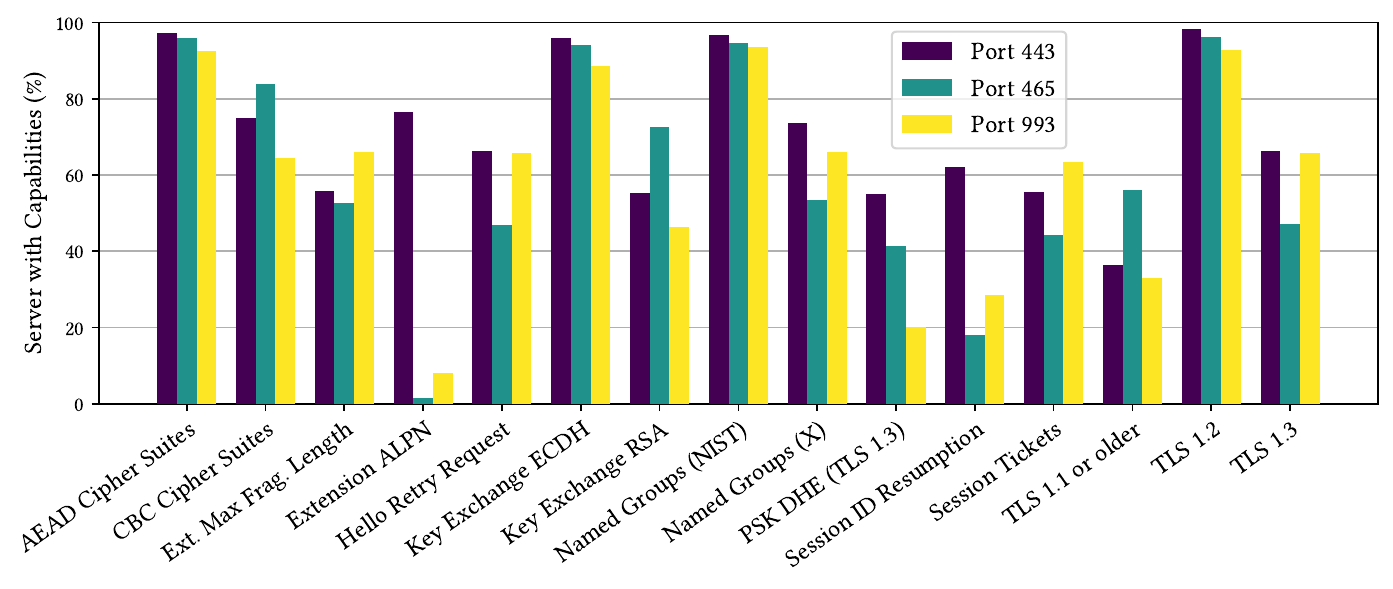}
    \caption{TLS Server capabilities observed during the scans on different ports.}
    \label{fig:capabilities}
\end{figure*}

In addition to the library distribution, we examine TLS capabilities supported by the servers which TLSident records along the way.
\Cref{fig:capabilities} provides an overview over the results.
Servers on port 443 usually offer more distinct capabilities than the other ports with all capabilities except outdated TLS versions available on at least every other server.
Notably, servers on port 465 are more often configured with support for old TLS versions, CBC cipher suites and the RSA key exchange.
However, the mail servers typically lack support for \gls{ALPN}, session resumption using pre-shared keys in TLS 1.3 and session IDs.
Despite RSA certificates being more popular, ECDH has a wider support as key exchange algorithm.
Additionally, every TLS 1.3 server seems to support Hello Retry Requests.
These statistics are beneficial for future work in the context of TLS library fingerprinting.
As observed in the performance evaluation, features only provide benefits for TLSident instance if they are indeed measurable.
Consequently, features associated with widely supported capabilities have the most practical relevance.

\subsection{Feasibility of Feature Minimization}
\label{sec:feature-minimization}

The Internet scans in the previous section follow a conservative approach, gathering more features than theoretically necessary to distinguish 10 libraries with the aim of increasing the reliability.
Subsequently, we examine the impact of efficiency increases on TLSident detections trying to optimize two contrary metrics: the average amount of required measurements and the preservation of detection quality.

First, we observe further potential redundancies despite redundant features already removed from the feature set $\mathcal F$ as described in \Cref{sec:feature-selection}.
However, this removal of redundancies took all instances of all considered libraries into account.
Stripped down to a library-level, we observe significantly more redundancies.
For example, the features \emph{offerManyAlgorithms} and \emph{offerManyCipherSuites} show different results for Botan 2.1.0 but are not selected for the Botan masked as they are not observable in later versions.
Since wolfSSL is the sole library that consistently exhibits both features, this can be regarded as a library-level redundancy.
Accordingly, we create the strategy TLSident-R in which we discard all but one feature from each set of redundancies selected uniformly at random.

Second, we consider a more sophisticated approach.
Currently, all features are measured before masks are applied.
This can be improved for dynamically discarding yet-to-measure features if no new information would be gained.
Normally, decision trees are an ideal data structure for efficient reduction of requests in fingerprinting.
However, in TLSident we only gain new information from measuring a successful feature.
If all features fail, all masks are applicable.
This is incompatible with decision trees which require information to be gained at each layer.
Instead, we employ an elimination process where we only request features which have the potential to exclude further libraries.
Still, we have to choose the next request from a potentially large set of features providing an information gain.
To determine an efficient ordering for the features, we propose a probabilistic model.
Let $\mathcal L$ be the set of all libraries, $L\subseteq\mathcal L$ the set of candidate libraries which we try to eliminate entries from, and $P(l)$ the probability that $l$ is the library powering a TLS server on the Internet.
Furthermore, we need a parameter $p_e$ which captures the probability that a library exhibits a feature although it is not part of the mask.
For simplicity, we assume it to be constant regardless of the library and feature.
The problem of choosing features in an optimal order which minimizes the amount of measured features shares some traits with the classical set cover problem.
In each step, we choose a feature which potentially contributes to the set of eliminated libraries $\overline L$ growing towards $\mathcal L$.
While solving set cover optimally is NP-hard, the greedy approach is less than $\ln n$ worse than the optimum~\cite{Slavik1996}.
Thus, we adopt a greedy approach and choose the feature $f$ which maximizes the probability of elimination $E(f)$.
$$ E(f) = \frac{\sum_{l\in L|m_{l,f}=1} P(l)}{\sum_{l\in L} P(l)} \left(1-p_e\right) $$
To be able to calculate the probability, it is necessary to estimate $P(l)$.
As this is unknown beforehand, we perform online estimation, i.e., the library distribution expected for the next scan target is derived from all previous observations.
We initialize the observations with a uniform distribution of a single instance per library: $o(l) := 1$.
Then, we can estimate the probability as follows.
$$ P(l) = \frac{o(l)}{\sum_{l\in\mathcal L} o(l)} $$
It should be noted that we do not need to estimate $0<p_e<1$ as it is a constant factor in $E(f)$ and, thus, does not effect the feature $f$ maximizing $E(f)$.
We call the strategy that implements this elimination process TLSident-E.


The dataset for evaluation is taken from the Internet measurements described in \Cref{sec:internet-measurements} by concatenating successful measurements for all ports.
In addition to the strategies above, we evaluate TLSident-ER, the combination of both minimization strategies.
Since all variants depend on random decisions, we perform 100 runs per strategy.

The results show that TLSident-R is able to remove more than half of the features, resulting in 32 measured features per scan target.
Independent of the eliminated features, it is able to perfectly replicate the results of TLSident without any loss of information.
For TLSident-E, there is a stronger reduction, amounting to a mean of 25.8 features on average.
However, in this case the precision decreases to 84\%.
This effect is even stronger for TLSident-ER with only 16.9 features requested on average and a precision of 73.5\% with respect to the baseline created by TLSident.
All variants have a recall of 100\% by design and their differences are statistical significant (Kruskal-Wallis H test, $H=276,\:p<0.01$).
In conclusion, feature minimization is feasible up to a certain degree but is inevitably connected to a loss of information afterwards (\textbf{RQ4}).

\section{Discussion}
\label{sec:discussion}


In this section, we discuss the approach for TLSident along with its performance and measurement results.
Additionally, we emphasize the limitations of our study and propose directions for future work.

\subsection{Specification-Guided Fingerprinting}

In the context of \gls{OS} fingerprinting, automatic fingerprint generation alleviates manual workload but, as \citeauthor{Richardson2010}~\cite{Richardson2010} argue, has four central challenges compared to expert-based approaches:
\begin{enumerate}
    \item \emph{Overfitting} is caused by integrating non-deterministic or configuration-dependent features into fingerprints.
    \item \emph{Indistinguishable software} may exist, i.e., it is not possible to create a fingerprint method telling these apart. Extraneous factors will likely result in overfitting in this scenario.
    \item \emph{Training bias} occurs if the training data is not representative of the general population.
    \item Automatic tools \emph{lack semantic understanding}. This hinders deep exploration of protocol functionality.
\end{enumerate}
These arguments apply to TLS library fingerprinting as well.
Still, we argue that the specification-guided approach of TLSident fits well into this scenario, offering high degrees of automation with its explainability solving many challenges.
With respect to overfitting, it is beneficial that the potential feature space $\mathcal F'$ comprises test cases which are, to a large extent, not affected by the libraries' configurations.
While indistinguishable behavior is clearly pertinent to TLS server library fingerprinting, TLSident's focus on specification requirements minimizes the possibility to utilize extraneous features prone to overfitting.
Training bias is combated by constructing the training data from a set of synthetic instances in various configurations and versions.
The results from the controlled environment show that these only cause a slight issue in the case of OpenJDK and, thus, attest an overall good diversity.
Last, the lack of semantic understanding does not apply to specification-guided approaches as all features can be tracked back to formulated requirements.
This facilitates the integration of deep protocol-specific knowledge.
Most significantly, we place an expert in the loop to ultimately reduce any overfitting to a minimum.
This is only possible since we do not rely on opaque classifiers regularly seen in active fingerprinting~\cite{Richardson2010}.
Only the meticulous analysis of library APIs and behaviors allowed to attribute critical protocol specification requirements to the application's set of responsibilities.
In the performance evaluation, the immediate effect of this could be observed.
Two GnuTLS applications exhibited most measured features due to invalid alert management while the third application behaved conforming.
Without this separation, the fingerprinting performance would decrease notably.
Moreover, our cross-stability evaluation stresses the importance of deriving features from a diverse set of reference instances.
In that regard, the \gls{TPG} has clear advantages over using sample binaries such as in the \gls{TDL}.
Though, it should be noted that the results for OpenJDK indicate that the configuration coverage is not complete.

Despite the introduction of configuration and version stability measures and associated thresholds to select suitable fingerprinting features, we mandated full configuration and version stability in the end.
This is only possible due to the large feature space that specification-guided testing offers.
In case further libraries, library versions or configurations are included, scenarios in which stable features get sparse become more likely.
Then, similarly to Botan for TLSident, multiple fingerprints need to be derived.
Configuration and version stability thresholds form an elegant way to find suitable points of separation.

A central observation shaping the design of TLSident is that, in most cases, applications can use libraries such that any feature is exhibited, i.e., any non-conformance appears.
In consequence, we propose the masking approach which focuses on a set of features which must always be present for a given library.
This approach is conceptually limited if the mask of a library is a subset of another one.
Inevitably, the observation implies that the larger mask may shadow the smaller one for some applications.
This limitation is clearly exhibited in the performance evaluation and resulted in the creation of the conservative TLSident-C variant which precision we deem sufficient to obtain a general impression of TLS server libraries deployed on the Internet.

Feature minimization by removing redundancies in TLSident-R is able to cut the number of measured features in less than half without any loss in performance.
Although a high reliability could be expected, the perfect results are surprising.
After all, it is certain that the features in question behave differently as evidenced on some TPG-generated instances.
On the other hand, the probabilistic elimination process of TLSident-E reduces feature measurements even further but at the cost of precision which is even stronger observable for TLSident-ER.
This trade-off is also known from active TLS application fingerprinting~\cite{Sosnowski2024}.
It should be noted that the TLS server capability detection phase prior to the feature scanning has constant cost and is not considered in our feature minimization strategies.

\subsection{Performance Evaluation}

The performance of TLSident is encouraging as it showcases a clear improvement towards the \emph{pylstar-tls} baseline algorithm.
Mainly, a drastic improvement in recall and in the precision with respect to exact results is observable, while efficiency is increased by orders of magnitude.
In an advanced experiment, we were able to reduce the TLSident's connections further by 50\% without any loss of performance and by 70\% at the cost of some precision.
It is challenging to discuss the performance of TLSident since there is no baseline algorithm available for comparison.
We try to obtain a general impression of the performance by comparing a sample of four methods from the related field of \gls{OS} fingerprinting.
There are varying objectives pursued in that area.
Level 1 OS distribution classification~\cite{Richardson2010} is closest to our scenario with 10 classification categories which, generally, all implement the same functionality.
In case other notions are used, we consider the scenario with highest comparability.
Ordered by publication date, we observe accuracies of 60\%~\cite{Richardson2010}, a false positive rate of less than 10\% in the best case~\cite{Gurary2016}, a non-specified ''classification performance'' of 86\% in the best case~\cite{Aksoy2017}, and precisions of 77\% and 41\% for the proposed method and a commercial baseline~\cite{Song2019a}.
Best case performances need to be taken with great care since this may resemble a hyperparameter choice based on the results, similar to our derivation of TLSident-C.
Overall, we argue that the performance is in line with expectations from \gls{OS} fingerprinting results, especially, considering the additional complexity through the applications' wrapping of TLS libraries and that TLSident is the first work in this area.

Additionally, the estimated precision in the controlled environment must be taken with care when transferred to a real environment.
Besides a higher instance diversity, non-uniform library distributions cause the most significant discrepancy.
Even a high precision of 90\% across the 10 libraries could potentially introduce an error rate equal to the prevalence of the most popular library if all errors are caused on it.
Unfortunately, this cannot be modeled in the controlled environment since there is no reliable information how the distribution might be shaped.
Therefore, we decided in favor of a balanced evaluation setup.
It should be noted that \gls{OS} fingerprinting suffers of a similar problem.
While \citeauthor{Richardson2010} prove the significant effect of bias on the classification performance~\cite{Richardson2010}, almost ten years later arbitrary distributions are still assumed without any reasoning~\cite{Song2019a}.

\subsection{Internet Measurements}

Despite the improvements achieved over the past baseline, the performance is not yet on a level required for many practical applications.
With TLSident's current accuracy, our conducted Internet measurements are designed to give an initial impression and must be carefully interpreted.
Furthermore, the results are affected by two additional uncertainties.
Firstly, the conservative nature of TLSident-C results in up to half of the detections being classified as \emph{unknown}.
We cannot make any statement about that partition.
Second and similarly, the distribution behind technical measurement errors may be biased.
Since TLS Attacker is a research framework, it cannot be expected to offer the same degree of interoperability compared to a full-fledged TLS implementation with decades of active deployments and testing.
Thus, there might be an application which sends or receives records that the other side cannot properly process and, therefore, could not be measured.
Last, there will be a share of TLS libraries powering servers on the Internet, which are not in our library selection.
Although they might comprise the set of unattributed detections, their fingerprints might also match.
Especially small masks such as for GnuTLS have a notable chance of accidentally matching unknown TLS libraries.
While the sample of unknown libraries in the controlled environment is too small for strong statements, an unknown library was indeed observed to match one of the small masks, strengthening that explanation.
By measuring the full set of features and evaluating feature minimization afterwards, we try to reduce the impact of unknown instances.
Still, as all of those uncertainties have an effect, we answer \textbf{RQ3} only in a highly contained manner.

The only indicators on the real-world TLS library distribution measured previously is available through the estimation of cryptographic libraries from \citeauthor{Nemec2017}~\cite{Nemec2017}.
They observe OpenSSL to have generated most RSA keys in TLS certificates, followed by a cluster of BouncyCastle, Crypto++, Libgcrypt, and Microsoft CryptoAPI.
Besides the observation that OpenSSL is the most popular cryptographic library for TLS servers, the other results stress that the measurement of cryptographic libraries is clearly distinct from TLS server libraries.
In fact, 3 out of the 4 cryptographic libraries contained in the runner-up cluster do not implement TLS at all.
Therefore, our result needs to be viewed as complimentary in that OpenSSL is most popular for TLS functionality as well as cryptographic key generation.

\subsection{Limitations}

The construction of a controlled evaluation environment is essential to estimate the real-world performance, i.e., detecting the TLS library reliably for unknown deployments.
While real-world applications are able to measure the fulfillment of the objective quite well, this methodology suffers from the practical issue that the amount of openly available applications for some libraries is very limited.
In consequence, small modifications such as the adjustment for potential OpenJDK overfitting and the derivation of TLSident-C, which are both motivated by the results observed on those applications, cannot be reevaluated in a scientifically sound manner.
Although we believe these improvements generalize well, the stated performance metrics must be taken with great care.
It may be argued that the collection of all open-source applications found for a given TLS library is sufficient.
However, there is no certainty that the collection is indeed complete and that there are no closed-source applications deployed.
Additionally, our approach neglects configurations of the applications which may have effects on the underlying libraries.

Throughout this paper, multiple decisions have been made with implications on the developed methods and results.
First, the analysis scope is restricted, excluding features unique to TLS versions before 1.2, focusing on ten selected libraries and deriving features from few well-chosen library configurations and versions.
In each case, decisions are taken towards choices with a larger practical applicability.
On the one hand, it can be argued that an increased scope may cause further performance improvements, although the additional scientific benefit is likely limited.
On the other hand, the effort for an all-embracing cover is impractical considering the combinatorial explosion of configuration parameters as well as the large amount of implementation revisions to consider.
This holds especially for the unstudied behavioral effects of library modifications, for example, in the form of backports and other distributor patches~\cite{Tasnim2025}.


\subsection{Future Work}

Based on our results, we propose multiple ways forward.
On the one hand, the classification performance of TLSident is open to enhancements.
Two central challenges indicated by the results are, first, shadowing of masks and, second, appropriate handling of mbedTLS and GnuTLS, since their API renders a significant share of features unstable.
For the proposal of an improved method, however, creating a representative and ideally reusable controlled evaluation environment is vital.
The primary option for this is the synthetic generation of representative instances based on real applications.
For this, all parameters, i.e., versions, configurations and library-specific API usage, must be considered and suitably formalized which is challenging, especially for the latter.

On the other hand, our approaches and observations can be transferred to related areas.
While active TLS application fingerprints mainly focus on the construction of ClientHellos~\cite{Althouse2023,Sosnowski2023,Sosnowski2024}, features deeper inside the protocol might improve classification performance as well.
This may help in the detection of \gls{C2} servers since, analogously to the Pyramid of Pain, these features are difficult to measure but also more complicated to be adapted by adversaries.
Additionally, the behavioral differences observed between distinct server configurations of the same TLS library indicates its relevance for all variants of testing approaches~\cite{Swierzy2024}.

\section{Conclusion}
\label{sec:conclusion}

\glsreset{TPG}
\glsreset{TDL}

In this paper, we presented TLSident, a method designed for active fingerprinting of TLS server libraries.
At its core, it builds upon a feature space derived from specification-guided testing and selects stable features based on observations of reference instance behavior.
These have been generated through our configuration-oriented server instance generator, the \gls{TPG}, which is able to capture the variety in configurations and versions.
The evaluations shows the general feasibility of this approach and attest TLSident a precision of 62\% with a recall of 80\%, clearly outperforming the effectiveness and efficiency of a previous algorithm.
For more reliable measurements, we propose TLSident-C as an alternative variant with an increased precision of 88\% at the cost of a lower recall.
Feature minimization is shown to be a feasible technique for reducing the size of measurements but with a degrading classification performance if less than 30 features are measured.
We are able to provide a first insight of the benefits that TLS library fingerprinting offers by conducting Internet measurements on web and mail server ports.
After manual inspections, we conclude that OpenSSL is likely the most popular TLS server library.
In conjunction with results on cryptographic library popularity~\cite{Nemec2017}, this implies that OpenSSL is the most popular software component for securing present-day network communications.
Consequently, providing sufficient resources for its maintenance is currently indispensable for digital society.
For the future, it could be a consideration to either promote a larger diversity in library deployments to weaken the impact of novel implementation-specific vulnerabilities or to establish additional measures to ensure the continuous maintenance of OpenSSL.

\appendix

\section{Ethics}

We followed standard practices for ethical Internet measurements.
Our scans have been designed to the lowest impact possible that still yield meaningful scientific insights.
The scans were based on TCP and TLS which offer no good possibility of including meta information on the campaign.
Thus, we set the PTR records of all scanning IPs to point to a server hosting an informational website with low barriers to opt out.
The presented TLS fingerprinting method does not strain server resources as up to 100 TLS handshakes are spread over multiple minutes, which is way below the load we expect servers to be able to handle.
We received multiple, mostly informational automated abuse reports during the scans.
In case they included any hint that the target network does not want to be scanned, we immediately blocked all corresponding connections.
Otherwise, we informed the administrators on our scanning activities which resulted in whitelisting of our IPs in some cases.

\section{Fingerprint Features}
\label{sec:all-features}

{

\emergencystretch=1em

A comprehensive list of selected fingerprinting features including their mapping to the library masks can be found in \Cref{tab:features}. s2n-exclusive features not included in the table are alpnExtensionLengthTLS12, beginWithChangeCipherSpec, beginWithFinishedTls12, clientKeyExchangeLength, earlyChangeCipherSpec, encryptThenMacExtensionLengthTLS12, finishedLengthTLS12, helloLengthTLS12, helloSessionIdLengthTLS12, includeFallbackSCSV, invalidAuthTag\-Tls12, PMWithWrongClientVersion, PMWithWrongPKCS1\-Padding, pointFormatExtensionLength, secondChange\-Ci\-pher\-SpecAfterHandshakeUnencrypted, secondClientHelloTls12, secondClientKeyExchangeAfterChangeCipherSpec\-Un\-en\-crypt\-ed, sendEmptyApplicationRecord, sendEmptyFinishedRecord, sendFinishedAfterServerHello, and verifyFinishedMessageCorrectTls12.

}

\newcommand{\err}{x}
\newcommand{\nil}{}

\begin{table*}
    \caption{Mapping of features to libraries. Subscripted digits for Botan denote the applicable version number. Features only applicable to s2n are listed in \Cref{sec:all-features} due to space limitations.}
    \centering
    \scalebox{.88}{%
        \begin{tabular}{lcccccccccc}
            \toprule
            \textbf{Feature} & \textbf{Botan} & \textbf{GnuTLS} & \textbf{Go} & \textbf{mbedTLS} & \textbf{NSS} & \textbf{OpenJDK} & \textbf{OpenSSL} & \textbf{rustls} & \textbf{s2n} & \textbf{wolfSSL} \\
            \midrule
            \emph{abortsSharedSecretZeroTls12} & \nil & \nil & \nil & \nil & \nil & \nil & \nil & \err & \nil & \nil \\
            \emph{abortsSharedSecretZeroTls13} & \nil & \nil & \nil & \nil & \nil & \err & \nil & \err & \nil & \nil \\
            \emph{acceptAnyRecVers} & \err\textsubscript 3 & \nil & \nil & \nil & \nil & \nil & \nil & \nil & \nil & \nil \\
            \emph{beginWithAppDataTls12} & \err\textsubscript 2 & \nil & \nil & \nil & \nil & \nil & \nil & \nil & \err & \nil \\
            \emph{beginWithAppDataTls13} & \nil & \nil & \err & \nil & \nil & \nil & \nil & \nil & \nil & \nil \\
            \emph{beginWithEmptyAppData} & \err\textsubscript 2 & \nil & \nil & \nil & \nil & \nil & \nil & \nil & \err & \nil \\
            \emph{ccsContentTest} & \nil & \nil & \nil & \nil & \nil & \nil & \nil & \nil & \err & \err \\
            \emph{clientHelloCompLenTLS12} & \nil & \nil & \nil & \nil & \nil & \err & \nil & \nil & \err & \nil \\
            \emph{deprecatedFormat} & \nil & \nil & \nil & \nil & \nil & \nil & \nil & \nil & \nil & \nil \\
            \emph{enforcesRecordLimit} & \nil & \nil & \nil & \err & \nil & \err & \nil & \nil & \nil & \err \\
            \emph{helloExtLenTLS12} & \nil & \nil & \nil & \nil & \nil & \err & \nil & \nil & \err & \nil \\
            \emph{invalidCBCPadding} & \err\textsubscript 3 & \nil & \nil & \nil & \nil & \nil & \nil & \nil & \err & \nil \\
            \emph{invalidCompression} & \nil & \nil & \nil & \nil & \nil & \err & \nil & \nil & \nil & \nil \\
            \emph{invalidLegacyVers\_ssl30} & \err\textsubscript 3 & \nil & \err & \nil & \nil & \nil & \nil & \err & \nil & \nil \\
            \emph{invalidRecContentType} & \nil & \nil & \err & \nil & \nil & \nil & \nil & \err & \nil & \err \\
            \emph{invalidRecContentTypeAfterEnc} & \nil & \nil & \nil & \nil & \nil & \nil & \nil & \err & \nil & \err \\
            \emph{isLastButDuplicatedExt} &  \err\textsubscript 3 & \nil & \nil & \nil & \nil & \nil & \nil & \err & \nil & \nil \\
            \emph{noOverlappingParameters} & \nil & \nil & \nil & \nil & \nil & \err & \nil & \nil & \nil & \nil \\
            \emph{offerManyAlgorithms} & \nil & \nil & \nil & \nil & \nil & \nil & \nil & \nil & \nil & \err \\
            \emph{offerManyCipherSuites} & \nil & \nil & \nil & \nil & \nil & \nil & \nil & \nil & \nil & \err \\
            \emph{omitKeyShare} & \nil & \nil & \err & \nil & \err & \nil & \nil & \err & \nil & \nil \\
            \emph{omitKeyShareAndSuppGroups} & \nil & \nil & \err & \nil & \nil & \nil & \nil & \err & \nil & \nil \\
            \emph{omitSignAlgsExt} & \nil & \nil & \nil & \nil & \nil & \nil & \nil & \err & \nil & \nil \\
            \emph{omitSuppGroups} & \nil & \nil & \err & \nil & \nil & \nil & \nil & \err & \nil & \err \\
            \emph{onlyInvalidEllipticCurve} & \nil & \nil & \nil & \nil & \nil & \err & \nil & \nil & \err & \nil \\
            \emph{pskKeyExModesExtLen} & \nil & \nil & \nil & \nil & \nil & \nil & \nil & \nil & \nil & \err \\
            \emph{pskKeyExModesExtListLen} & \nil & \nil & \nil & \nil & \nil & \err & \nil & \nil & \nil & \nil \\
            \emph{rejectResumptionAfterFatal} & \nil & \nil & \nil & \nil & \nil & \nil & \nil & \err & \nil & \err \\
            \emph{rejectsInvalidCurvePoints} & \nil & \nil & \nil & \nil & \nil & \nil & \nil & \err & \err & \nil \\
            \emph{rejectsPointsNotOnCurve} & \nil & \nil & \nil & \nil & \nil & \err & \nil & \err & \nil & \err \\
            \emph{renegotiationExtInfoLenTLS12} & \nil & \nil & \nil & \nil & \nil & \nil & \nil & \err & \err & \nil \\
            \emph{respectChosenCurveWithoutFormats} & \nil & \nil & \nil & \nil & \nil & \nil & \nil & \err & \nil & \nil \\
            \emph{respectCompatibilityWish} & \nil & \nil & \nil & \nil & \nil & \nil & \nil & \nil & \nil & \err \\
            \emph{respectCompatibilityWishWithHrr} & \nil & \nil & \nil & \nil & \nil & \err & \nil & \nil & \nil & \err \\
            \emph{respondsWithValidKeyUpdate} &  \err\textsubscript 3 & \nil & \nil & \nil & \err & \nil & \err & \err & \nil & \nil \\
            \emph{secondCcsAfterHandshake} & \nil & \nil & \nil & \nil & \nil & \nil & \nil & \nil & \err & \err \\
            \emph{sendClientHelloVersion0300} & \nil & \nil & \nil & \nil & \nil & \nil & \err & \nil & \nil & \nil \\
            \emph{sendEncAppRecOnlyZeroOctets} & \nil & \nil & \nil & \nil & \nil & \err & \nil & \err & \nil & \err \\
            \emph{sendEncryptedCCS} & \nil & \nil & \err & \nil & \nil & \nil & \nil & \nil & \nil & \nil \\
            \emph{sendHeartbeatReqAfterCke} & \nil & \nil & \nil & \nil & \nil & \nil & \nil & \nil & \err & \err \\
            \emph{sendLegacyCcsAfterFinished} & \nil & \nil & \err & \nil & \nil & \nil & \err & \nil & \nil & \nil \\
            \emph{sendUndefRecTypesWithCcsAndFin} & \nil & \nil & \nil & \nil & \nil & \nil & \nil & \err & \err & \err \\
            \emph{sendUndefRecTypesWithCHello} &  \err\textsubscript 2 & \nil & \nil & \nil & \nil & \nil & \nil & \err & \err & \err \\
            \emph{sendPskExtWithoutPskKeyExModes} & \nil & \nil & \err & \nil & \nil & \nil & \nil & \nil & \nil & \nil \\
            \emph{sendRecCipherOver2pow14plus2048} & \nil & \nil & \nil & \nil & \nil & \err & \nil & \err & \err & \nil \\
            \emph{sendRecCipherOver2pow14plus256} & \nil & \nil & \nil & \nil & \nil & \err & \err & \err & \nil & \nil \\
            \emph{sendRecPlainOver2pow14Tls12} & \nil & \nil & \nil & \nil & \nil & \err & \nil & \nil & \err & \nil \\
            \emph{sendRecPlainOver2pow14Tls13} & \nil & \nil & \nil & \nil & \nil & \err & \nil & \nil & \nil & \nil \\
            \emph{sendUnknownRequestMode} & \nil & \nil & \err & \nil & \err & \nil & \nil & \nil & \nil & \nil \\
            \emph{sendZeroLenAppRecTls13} & \nil & \nil & \nil & \nil & \nil & \err & \nil & \nil & \nil & \nil \\
            \emph{serverAdvOnlyUncompPointFormat} & \nil & \nil & \nil & \nil & \nil & \nil & \err & \nil & \nil & \nil \\
            \emph{serverHelloSniInResumption} & \nil & \nil & \nil & \nil & \nil & \nil & \nil & \err & \nil & \nil \\
            \emph{zeroLenRec\_Finished} &  \err\textsubscript 3 & \nil & \nil & \nil & \nil & \err & \nil & \err & \nil & \err \\
            \bottomrule
        \end{tabular}%
    }
    \label{tab:features}
\end{table*}


\bibliographystyle{ACM-Reference-Format}
\bibliography{refs}

\end{document}